\documentclass[11pt,a4paper]{article}

\usepackage[T1]{fontenc}
\usepackage{lmodern}
\usepackage[english]{babel}
\usepackage[margin=1in]{geometry}
\usepackage{microtype}
\usepackage{amsmath}
\usepackage{graphicx}
\usepackage[dvipsnames]{xcolor}
\usepackage{csquotes}
    \MakeOuterQuote{"}

\usepackage[style=authoryear-icomp,backend=biber,giveninits=true]{biblatex}
    \DeclareNameAlias{default}{family-given}
    \DeclareNameAlias{sortname}{family-given}
    \AtEveryBibitem{%
    \clearlist{location}%
    \clearfield{address}%
    \clearfield{month}%
    \clearfield{urlyear}%
    \clearfield{urlmonth}%
    \clearfield{urlday}%
    \clearfield{isbn}%
    \clearfield{issn}%
    \clearfield{note}%
}

\usepackage[colorlinks=true,linkcolor=blue!60!black,citecolor=blue!60!black,urlcolor=blue!60!black]{hyperref}

\title{Through Thick and Thin: London, Bauer, and the Challenge from QBism}
\author{William Malone\thanks{Department of Culture and Society (IKOS), Link\"oping University, Sweden. Email: \texttt{william.malone@liu.se}}
\and Harald A. Wiltsche\thanks{Department of Culture and Society (IKOS), Link\"oping University, Sweden. Email: \texttt{harald.wiltsche@liu.se}}}
\date{December 18, 2026}

\begin{document}

\maketitle

\begin{center}
\begin{minipage}{0.9\linewidth}
\small\noindent This is the submitted manuscript of an article accepted for publication by \emph{The British Journal for the Philosophy of Science}. Please quote the published version. \copyright~2026 The British Society for the Philosophy of Science.
\end{minipage}
\end{center}
\medskip

\begin{abstract}
\noindent Fritz London and Edmond Bauer's 1939 account of quantum measurement has been revived by Steven French as the basis for a phenomenological interpretation of quantum mechanics—the London-Bauer-French (LBF) interpretation—centred on the notion of correlationism and the constitution of a new objectivity. Jacques Pienaar, arguing from a QBist perspective, charges that LBF harbours a concealed Cartesian split: by representing correlation via the entangled wavefunction while allowing the observer to assign a collapsed state from an "internal" perspective, LBF reproduces the very subject-object dualism it claims to overcome. The charge gains concrete force from extended Wigner's friend scenarios, in which a protocol proposed by Baumann and Brukner shows that the collapsed state assignment yields empirically incorrect predictions. We argue that Pienaar's criticism is important but ultimately misguided. It rests on a naturalistic misreading of correlation as a state of affairs, and on a failure to distinguish the different senses in which the quantum formalism can represent. We introduce a distinction between thin and thick representation, and develop a three-level account of phenomenological engagement with the correlational situation---operative immersion, natural-attitude objectification, and reflective articulation---that shows why Pienaar's dilemma does not arise within LBF and  relocates the Baumann-Brukner result within the natural attitude, where it belongs.
\end{abstract}

\section{Introduction}

Over the last decade, phenomenology of physics has emerged as an active area of inquiry (cf., for an overview, \cite{wiltschePhenomenologicalApproachesPhysics2020, berghoferPhenomenologyPhysics2024}). Quantum physics has become a particularly important testing ground for this development (cf., e.g., \cite{barzegarPhenomenologicalApproachEpistemic2020, bilbanPhenomenologicalApproachQuantum2020, creaseIntroductionPhenomenologyQuantum2021, magerHeisenbergianExplanationHusserlian2021a, frenchPhenomenologyPerspectivalismQuantum2024, tremblayePhenomenologicalConstitutionQuantum2022, berghofer_phenomenology_2023, berghoferWaveFunctionRealism2026}). Within this literature, three competing approaches seek to account for the peculiar role of the observer in quantum mechanics, i.e. the theory's apparent linking of outcome and state assignment to specific observational situations. The first is the London-Bauer-French line, according to which Fritz London and Edmond Bauer already anticipated a genuinely phenomenological conception of measurement, one centred on correlation and the constitution of a new objectivity \parencite{frenchPhenomenologicalSolutionMeasurement2002, wheeler_theory_1983, french_phenomenological_2023, frenchFrenchViewLondon2025}. The second is QBism, which likewise places the observer at the heart of quantum theory, but in a way some argue is better suited to phenomenological development \parencite{fuchsQbismWhereNext2023, bitbolQBismEcophenomenologyQuantum2023, schackQBistReadsMerleauPonty2023}. The third is the reconstruction program, where the ambition is to rethink the theory from the ground up in light of phenomenological, operational, and mathematical constraints \parencite{goyalRoleReconstructionElucidation2023, berghoferHusserlMathematizationNature2020}.
    
This paper is concerned with the first two options. It takes up Jacques Pienaar's (\citeyear{pienaar_french_2025}) criticism of Steven French's reading of London and Bauer \parencite{frenchPhenomenologicalSolutionMeasurement2002, french_phenomenological_2023, frenchFrenchViewLondon2025}, whose position we call the London-Bauer-French interpretation (henceforth \textit{LBF}). French reads London and Bauer as disclosing quantum mechanics as a theory of knowledge, framed by phenomenological correlationism. Pienaar, by contrast, advances his criticism from a QBist perspective, presenting QBism not merely as a corrective to LBF but as the more promising option for phenomenologists. His claim is that LBF fails on its own terms: despite its phenomenological ambitions, it harbours a \enquote{concealed Cartesian split} between subject and object \parencite[4]{pienaar_french_2025}. 
    
We argue that Pienaar's criticism is important but ultimately misguided. It is important because it exposes a genuine ambiguity in how LBF conceives the representational role of the entangled state; it is misguided because it assumes that LBF must represent correlation, via the formalism, as a describable \enquote{state of affairs} \parencite[5]{pienaar_french_2025}. Once correlation is understood transcendentally---not as one more item in the inventory of the world, but as the condition under which subjectivity and objectivity can be articulated at all---thin and thick modes of representation can be distinguished, and the charge of concealed Cartesianism fails. The paper therefore has a double aim: to defend LBF against Pienaar's QBist critique, and to show that this defence succeeds only if LBF is stated more carefully than in either French's or Pienaar's formulations. The dualism Pienaar diagnoses is, we argue, the product of LBF's failure to distinguish three levels at which the correlational situation is engaged---operative immersion, natural-attitude objectification, and reflective articulation (§\ref{sec:levels}). Through this distinction we provide the detailed phenomenological treatment of observer-relative state assignments in extended Wigner's friend scenarios that French acknowledges as an outstanding task for LBF \parencite[7]{french_response_studies2025}.
        
\section{London and Bauer}

To understand LBF, we return to London and Bauer’s original text \parencite{london_theorie_1939, wheeler_theory_1983}, where the ideas French elaborates are first developed. Their main claim is that the observer plays an essential role in quantum measurement—though exactly how they are involved is precisely the point at issue. Central to their account is the notion of “correlation” \parencite[248]{wheeler_theory_1983} between the outcomes of measurements on entangled\footnote{London and Bauer do not use the term "entanglement", introduced by \textcite{schrodinger_discussion_1935} only a few years before their 1939 text, but the formalism they discuss is unambiguously that of entangled states.} subsystems, a notion which French takes up in his phenomenological reading (§\ref{sec:LBF}).

London and Bauer characterise entangled states as being "composed of two [or more] subsystems" \parencite[245]{wheeler_theory_1983} that cannot be described independently. For two entangled subsystems, the composite state has the form:

\begin{equation}
    \Psi(x,y)=\sum_{k,\rho}\Psi_{k\rho}u_k(x)v_\rho(y)
    \label{entangled state}
\end{equation}

\noindent where $u_k(x)$ and $v_\rho(y)$ are eigenfunctions of the two subsystems, and $\Psi_{k,\rho}$ are coefficients that couple them together. These coefficients encode "statistical correlations" \parencite[248]{wheeler_theory_1983} between the subsystems by  jointly determining the probability distributions for measurements performed on each one.

\textcite[250]{wheeler_theory_1983} employ this notion of correlation to describe the relationship between a quantum object and an apparatus, which become entangled in measurement. The object has eigenfunctions $u_k(x)$, with eigenvalues $f_k$ of some observable $F$;  likewise, the apparatus has eigenfunctions $v_\rho(y)$ and eigenvalues $g_\rho$ of an observable $G$ corresponding to its output. Once coupled, object and apparatus are described by the entangled state of equation \ref{entangled state}.
    
Correlation alone, however, does not let one subsystem measure the other: the outcomes $f_k$ and $g_\rho$ must first be coordinated, so that one can "deduce from a $g_\rho$ the corresponding $f_k$" \parencite[250]{wheeler_theory_1983}. For London and Bauer, coordination is, at the formal level, a relabelling of apparatus eigenvalues by the object eigenvalues they track---a step that presupposes, but brackets, the physical arrangement of the apparatus. Coordinated outcomes can then be represented by a single index, transforming equation \ref{entangled state} into

\begin{equation}
    \Psi(x,y)=\sum_{k}\Psi_{k}u_k(x)v_k(y).
    \label{object-apparatus}
\end{equation}

\noindent Now "we know with certainty that if $G=g_k$ then $F=f_k$" \parencite[251]{wheeler_theory_1983}.

Still one crucial element is missing: an observer. London and Bauer state that "a measurement is achieved only when the position of the pointer [i.e. the state of the apparatus] has been \emph{observed}" \parencite[251]{wheeler_theory_1983}. They offer the following explanation.

\begin{quote}
    It is precisely this increase of knowledge, acquired by observation, that gives the observer the right to choose among the different components of the mixture\footnote{London and Bauer use the term `mixture' to refer to superpositions \parencite[145]{french_phenomenological_2023}.} predicted by theory, to reject those which are not observed, and to attribute thenceforth to the object a new wave function, that of the pure case which he has found. \parencite[251]{wheeler_theory_1983}
\end{quote}
    
\noindent This passage reveals the distinctive feature of London and Bauer's interpretation: measurement is a conscious act by which the observer selects one component of the superposition---an active "choice"---and "attributes" a new, definite wavefunction to the object. To formalise this, London and Bauer include the observer as another subsystem in the entangled state of observer, apparatus and object, extending equation \ref{object-apparatus} to

\begin{equation}
    \Psi(x,y,z)=\sum_{k}\Psi_{k}u_k(x)v_k(y)w_k(z).
    \label{object-apparatus-agent}
\end{equation}

\noindent where $w_k(z)$ are the eigenfunctions for observer-states in which the outcomes indexed by $k$ have been registered.

Describing the observer as part of the entangled state assumes that their state is correlated with the states of the apparatus and the object. This enables the final step of measurement, in which the observer "cut[s] the chain of statistical correlations summarized in $\sum_{k}\Psi_{k}u_k(x)v_k(y)w_k(z)$ by declaring `I am in the state $w_k$' or more simply, `I see $G=g_k$,' or even directly, `$F=f_k$'" \parencite[252]{wheeler_theory_1983}. Unlike object and apparatus, the observer, on London and Bauer's view, "possesses a characteristic and quite familiar faculty which we can call the `faculty of introspection'. He can keep track from moment to moment of his own state" \parencite[252]{wheeler_theory_1983}. Correlation---arising from entanglement---is thus what allows the observer's "immanent knowledge" \parencite[252]{wheeler_theory_1983} of their own state to deliver knowledge of both the apparatus and the object.
    
However, for London and Bauer, measurement is more than the acquisition of knowledge: "by it the observer [also] establishes his own framework of objectivity" \parencite[252]{wheeler_theory_1983}. More specifically, "the consciousness of an `I' [...] separate[s] himself from the former function $\Psi(x,y,z)$ and, by virtue of his observation \emph{set[s] up a new objectivity} in attributing to the object henceforward a new function $\psi(x)=u_k(x)$" \parencite[252]{wheeler_theory_1983}.
    
But what does it mean to "set up a new objectivity"? In this picture the observer is not a mere recipient of information but is the one who sets up, attributes, or chooses the collapsed state---this is not a purely epistemic process. London and Bauer do not, however, specify how exactly the collapse of the wavefunction depends on the observer, and this ambiguity has licensed diverging readings. \textcite{putnamCommentsCommentsComments1964} takes London and Bauer to be committed to a consciousness-causes-collapse view, which he and \textcite{shimonyRoleObserverQuantum1963} criticize; \textcite{french_phenomenological_2023} argues that the causal reading misunderstands London and Bauer, and that a non-naturalistic, phenomenological framework better captures their actual commitments. We explore French's reasons in §\ref{sec:LBF}. But it is worth stressing at the outset that the phenomenological framework is suggested by London and Bauer themselves. At the close of their manuscript, they direct the reader explicitly to phenomenology:

\begin{quote}

What has just been said relates to an important philosophical problem that we cannot enter into here: the determination of the necessary and sufficient conditions for an object of thought to possess objectivity and to be an object of science. [...] More recently Husserl [...] has systematically studied such questions and has thus created a new method of investigation called "Phenomenology". \parencite[259]{wheeler_theory_1983}

\end{quote}

\noindent This is no passing allusion. London and Bauer name phenomenology as the method for precisely the problem their account of measurement raises---the constitution of objectivity---and they do so advisedly: London was himself steeped in the phenomenological tradition, having studied with Pfänder and published in Husserl's \emph{Jahrbuch} \parencite{fritzUberBedingungenMoglichkeit1923, FritzLondonScientific}. The consciousness-causes-collapse reading does not merely miss a subtlety; it overrides the authors' own signposting of how their account is to be understood.\footnote{It should be mentioned that there are minimalist interpretations of London and Bauer according to which consciousness plays no essential role \parencite{buenoTherePlaceConsciousness2019}. We do not engage this line here; our concern is the LBF reading and Pienaar's QBist objection to it.} What that phenomenological reading actually looks like is French's achievement, and it is to French that we now turn.
    
\section{London, Bauer and French}\label{sec:LBF}

    French builds on London and Bauer by arguing that the statistical correlation of which they speak is an instance of correlation in the phenomenological sense---making correlation the crucial link between phenomenology and the quantum formalism. But the term "correlation" first requires clarification.
    
    Phenomenologically, "correlation" refers to the mutual involvement between experiencing subjects and experienced objects in any act of experience \parencite{jeanCorrelationConceptPhenomenology2026}. Understanding the nature of this relation is one of the central aims of phenomenology. Specifically, phenomenologists seek to understand how objects are given in experience or---in more technical terms---to describe the structure of intentionality. Phenomenologists pursue this aim through reflection, attending to the structures of experience in order to reveal how objects are given in it.
    
    Take the visual experience of seeing a tree. By reflecting on this experience, one discovers that it has a \emph{horizonal} structure---that at any moment only some of the tree's profiles are given, while others are anticipated or potentially accessible. This horizon can be explored through bodily movements that change one's perspective on the object. This process of variation reveals invariances across the shifting profiles---invariances that allow us to apprehend the tree as one and the same object possessing properties such as solidity and three-dimensionality. The idea that objects are given in an explorable horizon generalises to all types of experience, not just visual experience. Horizonal structure is therefore a pervasive feature of intentionality---that is, of the correlation between subject and object \parencite{yoshimiHusserlianPhenomenology2016, smithHusserl2006a}.

    Correlation, in the phenomenological sense, is not only relational but also fundamental: subject and object do not exist independently of their correlation. Following \textcite{zahavi_husserls_2018}, \textcite{french_phenomenological_2023} calls this thesis "correlationism":

    \begin{quote}
        The core idea is that for something to be real it must be presentable to us in experience and for something to be presentable in that way, there must be a relation between the object and a conscious subject, which by virtue of that relation must be understood as interdependent. \parencite[115-6]{french_phenomenological_2023}
    \end{quote}
    
    \noindent Correlation, on this view, is primary: the relation is "constitutive of its relata, rather than the other way around" \parencite[115]{french_phenomenological_2023}. To mark their mutual dependence, Husserl calls subject and object the two "poles" of correlation, the "ego-pole" and the "object-pole" \parencite[182]{husserl_crisis_1978}.

French focuses on two aspects of London and Bauer's account, describing each in terms of correlation: the measurement process as an act of reflection, and the meaning of the wavefunction. Turning first to the measurement process, French argues that what London and Bauer call "separation" 
    
    \begin{quote}
        should not be thought of in terms of consciousness, that is the ego, `causing', in whatever sense, the wave-function to collapse, but rather as that of the mutual separation of both the ego-pole and the object-pole through the characteristic act of reflection. \parencite[147]{french_phenomenological_2023}
    \end{quote}
    
    \noindent French borrows the term "separation" from London and Bauer's description of the collapse of the wavefunction. But French is not describing measurement as merely the formal transition from the entangled state to separable subsystem states. On his reading, separation is, in explicitly phenomenological terms, the separation of the ego-pole and the object-pole of correlation.

    This characterisation of measurement establishes a close relationship between the entangled wavefunction and correlation. French articulates this relation by claiming that correlation is

    \begin{quote}
        expressed via the total wave-function [...] with the separation effecting a definite outcome as recorded by the measurement apparatus, a definite state, as ascribed to the system, and a definite belief as held by the observer. \parencite[36]{frenchFrenchViewLondon2025}
    \end{quote}

    \noindent Although French does not specify how the entangled wavefunction "expresses" correlation, the claim appears to be that the mutual dependence of subject and object is formally encoded in the statistical correlation between the entangled subsystems of observer, apparatus and object (equation \ref{object-apparatus-agent}).

    But where does this leave the post-measurement states of observer, apparatus and object, given that they are not entangled? Though these separated states no longer describe the subject-object correlation, they remain consistent with correlationism, which denies not the subject-object distinction but only its primitiveness: subjects and objects are the interdependent relata of correlation \parencite[148]{french_phenomenological_2023}. The post-measurement states are constituted from that underlying correlation and so remain interdependent even after "separation": measurement is not a complete sundering of subject and object but a shift in attention from their correlation to its relata. French summarises this in the following passage:
    
    \begin{quote}
        It is by engaging in this act of introspection referred to by London and Bauer that the relevant correlation in the measurement context is made manifest, with the ego-pole and object-pole established as relata and a ‘new objectivity’ constituted. \parencite[148]{french_phenomenological_2023}
    \end{quote}

    \noindent Measurement, in other words, is the process by which subjects reflect on their relation to the observed object and thereby constitute both the object as observed and themselves as observing. French's crucial move is to broaden correlation, showing that London and Bauer's statistical correlation between observer, apparatus, and object already presupposes the intentional subject-object relation.
    
\section{Pienaar's criticism}

Pienaar argues that LBF is internally inconsistent. To make the charge precise, he reconstructs LBF around three core commitments: first, a correlationist view following \textcite{zahavi_husserls_2018}, according to which correlation, in the phenomenological sense of the term, is a fundamental structure antecedent to the subject-object split; second, the postulate that this correlation is objectively represented by the entangled wavefunction; and third, the claim that London and Bauer's act of introspection should be read phenomenologically, following \textcite{gurwitschNonEgologicalConceptionConsciousness1941}, as a reflective act that gives rise to the ego-pole and object-pole as relata \parencite[2-3]{pienaar_french_2025}. Pienaar's criticism only targets the second commitment. Representing correlation via the entangled state, he argues, generates a "concealed Cartesian split" that is incompatible with correlationism. This criticism is not offered from a neutral standpoint: Pienaar argues from a QBist perspective, and his aim is not merely to identify a flaw in LBF but to suggest that QBism provides phenomenologists with a more coherent alternative \parencite[1-2]{pienaar_french_2025}.

The split arises, on Pienaar's account, because LBF is committed to two state assignments that must both apply within a single measurement situation: the entangled state of the observer-apparatus-system, valid from an "external" view, and the collapsed state, valid from an "internal" view \parencite[4]{pienaar_french_2025}. This difference, Pienaar argues, is not merely a matter of how the observer attends to her situation; it functions as a subject-object division. The internal-external distinction "\emph{functionally} performs the role of an object-subject split, that is, it represents a Cartesian split in disguise" \parencite[4]{pienaar_french_2025}.

Admittedly, some of French's own formulations invite this reading. In a passage that Pienaar singles out \parencite[4]{pienaar_french_2025}, French elaborates on the internal-external distinction as follows: 
    
\begin{quote}
    As we have seen, the observer is included in the superposition---at least from the external perspective. Internally, as it were, the observer does become separated and in that separation, is no longer described by the formalism. [...] From this internal perspective, the observer, as an "I" or ego, is not a "natural" object at all, but rather a phenomenological one. There simply is no possibility of describing the observer \emph{in this sense} in quantum mechanical or any other physical terms---indeed, there never was. \parencite[155]{french_phenomenological_2023}
\end{quote}
        
\noindent Here French aligns the internal-external distinction with a distinction between natural and phenomenological objects, where only the former are describable in physical terms. For Pienaar, this move sharpens the critique: if the observer qua phenomenological subject falls outside physical description altogether, the collapsed state that the observer is "entitled" \parencite[4]{pienaar_french_2025} to assign is left without a clear physical meaning, while the entangled state retains its descriptive authority. The internal-external distinction thereby does precisely what a Cartesian split does---it assigns subject and object to separate ontological domains \parencite[4]{pienaar_french_2025}.

The force of this charge depends on a further observation about the predictive asymmetry between the two state assignments. The entangled state accurately predicts the outcome statistics for any measurement performed on the composite observer-apparatus-system, whereas the collapsed state does not \parencite[4]{pienaar_french_2025}. This asymmetry places LBF in what Pienaar describes as a dilemma. On one horn, if the collapsed state is set aside as invalid, LBF retains only the entangled state as descriptively authoritative. But then, as in many-worlds, the universal wavefunction is never superseded by a collapse, and LBF becomes, in effect, a "many-worlds interpretation with a phenomenological gloss" \parencite[4]{pienaar_french_2025}. On the other horn, if the reflective act is taken to produce a genuine change in the physical state of the system, LBF becomes precisely the consciousness-causes-collapse reading that French is at pains to reject. French attempts to navigate between these horns by describing the transition from entangled to collapsed state as a phenomenological "shift in perspective" \parencite[5]{pienaar_french_2025} rather than a causal or physical event. This middle path, Pienaar argues, is unstable. The collapsed state remains a quantum state assignment with definite statistical implications, and those implications can in principle be shown to be incorrect---an issue to which we will return.
        
This point is illustrated by the "Wigner's friend" thought experiment in which two scientists, Wigner and his friend, are outside and inside a laboratory respectively \parencites{wheeler_remarks_1983}{baumann_wigners_2020}. Inside the laboratory, Wigner's friend performs a measurement on a quantum system. Consider, for example, an electron in a superposition of spin up and down in the z-direction:
        
        \begin{equation}
            |\psi\rangle = \frac{1}{\sqrt{2}}( |\uparrow\rangle + |\downarrow\rangle ).
        \end{equation}
    
\noindent Measuring with the Pauli-z spin operator $\sigma_z=|\uparrow\rangle\langle\uparrow| - |\downarrow\rangle\langle\downarrow|$, Wigner's friend will obtain eigenvalues $\lambda=1$ or $\lambda=-1$ each with probability $1/2$. According to the projection postulate, Wigner's friend should then update the quantum state of the electron to the eigenstate of $\sigma_z$ that corresponds with the observed eigenvalue. In this case, the updated state $|\psi'\rangle$ would be either $|\psi'\rangle=|\uparrow\rangle$ or $|\psi'\rangle=|\downarrow\rangle$.
        
Outside the laboratory, Wigner is ignorant of his friend's measurement outcome. Assuming that Wigner's friend can be modelled by quantum mechanics---which both LBF and QBism permit, provided it is Wigner and not the friend herself who does the modelling---then, from Wigner's perspective, his friend has now become entangled with the system they measured. This joint system can be represented by the entangled wavefunction,

        \begin{equation}
            |\Phi\rangle = \frac{1}{\sqrt{2}}( |\uparrow U\rangle + |\downarrow D\rangle )
        \end{equation}

\noindent where $|U\rangle$ and $|D\rangle$ represent the state of Wigner's friend having observed the measurement outcome corresponding to $|\uparrow\rangle$ and $|\downarrow\rangle$ respectively. It is clear that the states assigned by Wigner and his friend ($|\psi'\rangle$ and $|\Phi\rangle$) are different. However, this is partly because they encompass different subsystems: Wigner's  state containing both the quantum object and his friend; the friend's state only containing the quantum object. For the sake of comparison, Wigner's friend can add themselves into their state assignments in the following way,

        \begin{equation}
            |\Psi'\rangle = \left\{
                \begin{array}{l}
                        |\uparrow U\rangle\\
                        |\downarrow D\rangle
                \end{array}
            \right.
        \end{equation}
        
\noindent Wigner and his friend now have different state assignments ($|\Phi\rangle$ and $|\Psi'\rangle$) for the same system, which, in turn, predict different measurement statistics. From Wigner's perspective, the quantum system and his friend are in the entangled state $|\Phi\rangle$; from the perspective of Wigner's friend, they and the quantum system are in a definitive state $|\Psi'\rangle$ corresponding to the eigenvalue they observed. 

This example illustrates Pienaar's point that the difference between the "internal" collapsed state ($|\Psi'\rangle$ in this case) and the "external" entangled state ($|\Phi\rangle$ in this case) is more than just a shift in perspective. Pienaar argues that French privileges the external state $|\Phi\rangle$ by taking it to be "correct, in the sense that it accurately predicts the outcome statistics for any measurements performed on all or part of the observer-apparatus-system conjunction" \parencite[4]{pienaar_french_2025}. This asymmetry has concrete consequences: \textcite{baumann_wigners_2020} describe a protocol in which Wigner measures the composite system in a superposition basis and communicates the outcomes to his friend such that the friend is forced to recognize that their collapsed state assignment yields incorrect predictions. The friend cannot perform any analogous measurement on Wigner that would vindicate their own assignment at the expense of his. The collapsed state is thus not merely different from the entangled state---it is, on the presumption of the entangled state's correctness, demonstrably inadequate.

This returns us to Pienaar’s dilemma. French cannot simply discard the collapsed state, since that would leave only the universal entangled state and reduce LBF to a many-worlds interpretation with phenomenological decoration. But French cannot give it full physical standing either, since that would reinstate the consciousness-causes-collapse reading he rejects. The collapsed state is therefore consigned to a phenomenological register that floats above the physical description provided by the entangled state---and it is precisely this stratification, Pienaar argues, that functions as the concealed Cartesian split \parencite[4-5]{pienaar_french_2025}.
    
\section{What Pienaar (and French) get(s) wrong}

In our view, Pienaar's criticism is important and not easily dismissed. He is right that French's internal-external distinction is unstable as formulated: its dualistic overtones sit uncomfortably with LBF's correlationist ambitions, and French's alignment of it with the "natural"/"phenomenological" object distinction only sharpens the tension. The Scylla-Charybdis dilemma is well-constructed, correctly identifying that LBF can neither abandon the collapsed state (on pain of many-worlds) nor grant it full physical standing (on pain of consciousness-causes-collapse). And the Wigner's friend thought experiment tightens the screw further: the instability is not merely verbal but has concrete empirical consequences---the friend's collapsed assignment can, in principle, be shown inadequate by measurements Wigner performs on the total system. Any adequate response must therefore engage the dilemma on its own terms, not merely reassert LBF's phenomenological ambitions.

Nevertheless, Pienaar's criticism rests on a presupposition that, once identified, undermines the dilemma from the ground up. It concerns the status of the entangled state, and enters through Pienaar's use of the term "correct" \parencite[4]{pienaar_french_2025}. Pienaar writes that, according to French, "the `external' entangled state assignment is supposed to be \emph{correct}, in the sense that it accurately predicts the outcome statistics for any measurements performed on all or part of the observer-apparatus-system conjunction" \parencite[4]{pienaar_french_2025}. French does indeed write this way: the composite state "is \emph{correctly} described `externally', via the formalism of QM, in terms of a superposition" \parencite[\mkpageprefix{149}; our emphasis]{french_phenomenological_2023}. But "correct" is ambiguous. If it means only that it makes empirically adequate predictions of measurement outcomes for any measurement on the entangled system, then both French and Pienaar agree that, \emph{within the LBF framework}, it is correct. By the same criterion, the collapsed state is, of course, incorrect, as it is a different state. But Pienaar does not use "correct" and "incorrect" merely as labels of empirical adequacy. The full meaning of these terms is revealed in a later passage where Pienaar writes,

\begin{quote}

if we reject the basic premise that the outcomes actually observed by Wigner will vindicate his entangled state assignment, then no problem would arise. Indeed following QBism [...], we could hold that Wigner and his friend's state assignments do not describe \emph{states of affairs} [...]. \parencite[\mkpageprefix{5}; our emphasis]{pienaar_french_2025}

\end{quote}

\noindent The contrast makes clear that for Pienaar, the entangled state's correctness in LBF means it describes a \emph{state of affairs}, not merely that it is empirically adequate. And when he characterizes LBF as taking the entangled state to be "descriptive of the underlying correlation" \parencite[5]{pienaar_french_2025}, this correlation itself becomes a state of affairs---something objectively present in the world, representable in a robust, object-directed sense.

But this is precisely what phenomenological correlationism denies. Correlation, in the sense both French and Pienaar invoke (via \textcite{zahavi_husserls_2018} and, ultimately, Husserl), is not a natural state of affairs but a transcendental structure---the condition under which subjects and objects can appear at all. As such, it is not representable in the naturalistic sense Pienaar assumes. Treating correlation as a state of affairs does not describe it more precisely but misconstrues its ontological status altogether, substituting a naturalized surrogate for the transcendental relation phenomenology studies. Pienaar's dilemma only gets off the ground if the entangled state represents correlation as a natural state of affairs. Once that assumption is rejected, the two horns lose their grip together: the entangled state need not be a privileged physical description of an objective domain, nor the collapsed state a rival or inferior description of the same one. Their apparent competition is an artifact of the naturalistic misreading, not a structural feature of LBF.  

That Pienaar's argument rests on a naturalistic misreading of correlation is not lost on French. In his most recent reply to Pienaar, French addresses the Scylla-Charybdis dilemma directly, and argues that both horns rest on a misconstrual of what LBF is committed to \parencite{french_response_studies2025}. His response proceeds in two interconnected moves.

The first move is to argue that neither "reality" nor "physical" should be understood in the realist sense Pienaar's dilemma presupposes. For London and Bauer, French insists, "quantum mechanics cannot be exhaustive of 'reality' because it is not representational in the \emph{required sense}" \parencite[\mkpageprefix{7}; our emphasis]{french_response_studies2025}. Naive realism must be abandoned because reflection on measurement reveals the constitutive role of consciousness. The change effected by the reflective act, likewise, cannot be described in "physical" terms as understood from within the naively realistic stance---devoid of the subjective element Husserl argued had been excised from modern science. Yet the act is not changeless: understood phenomenologically, it yields a genuine transformation of the observer's situation, one in which she can now articulate a definite outcome \parencite[7]{french_response_studies2025}.

The second move addresses the status of the ego- and object-poles within the superposition. French develops it primarily in response to Zahavi's concern about the fundamentality of correlation \parencite{zahaviQuantumPhenomenologyMeasurement2025}, but it bears equally on Pienaar's charge. Drawing on \textcite{gurwitschPhenomenologyTheoryScience1974}---a phenomenologist with whom London discussed phenomenology and physics during their years together in Paris\footnote{French traces a plausible line of influence from Gurwitsch to Fritz London's take on the measurement problem, grounded in these discussions \parencite[137]{french_phenomenological_2023}.}---French argues that the poles are not pre-existing relata the reflective act uncovers. Following Husserl's claim that the Ego is "latent" prior to reflection and "steps forth" only in reflective regard, both poles are instead genuinely constituted in that act. The superposition accordingly describes a condition in which they are present only latently: not as fully individuated terms but as moments of a structure not yet articulated \parencite[3-4]{french_response_studies2025}. French reinforces this with an analogy to ontic structuralism: the structuralist provisionally posits objects as elements of a group to fix the mathematical structure, then discards them as non-fundamental; LBF likewise posits the poles as terms within the superposition to articulate its structural constraints, without treating them as ontologically basic \parencite[4]{french_response_studies2025}. This, French contends, dissolves the Cartesian-split charge: if the poles are not there prior to the reflective act, there is no pre-reflective domain of fully constituted objects for the act to supervene on, and the internal-external distinction does not carve out two separate ontological realms.

French's response goes a considerable way toward answering Pienaar's charge, but not far enough. His claim that quantum mechanics is not representational "\emph{in the required sense}" \parencite[\mkpageprefix{7}; our emphasis]{french_response_studies2025} rightly distances LBF from the naive realist picture in which the formalism mirrors an observer-independent state of affairs. But "\emph{in the required sense}" does a great deal of work: it says \emph{not that kind of representation} without saying what kind it is, which is where Pienaar can press back. 

Neither of French's two moves tells us what the entangled state is positively doing---what it articulates, and in what sense. Pienaar can respond: whatever "latent" means, the entangled state still describes something, and that something---the structure within which the poles are latent---has the character of a state of affairs relative to the collapsed state. The structuralist, after all, takes the mathematical structure to represent physical structure; French has not explained why the entangled state does not as well.

There is a further pressure point, where French's response is most visibly insufficient. The latent/stepping-forth move works well for Wigner's friend: she is immersed in the correlational situation pre-measurement, and the poles emerge for her only through a reflective act. For her, the entangled state can be read as articulating the correlational structure of her situation---the open field of correlated possibilities within which any determinate outcome emerges. The latency of the poles belongs to this pre-reflective engagement, prior to the constitution of any subject-object duality. When Wigner assigns an entangled state to the composite of friend, apparatus, and measured system, however, it cannot function this way. Wigner is not pre-reflectively immersed in the same situation: he assigns a state from the outside, within the natural attitude, as an objective, physical description of his friend's situation. The entangled state can thus be read in two ways: as articulating a correlational structure from within, or characterizing a state of affairs from the outside. French's apparatus only addresses the first, leaving the asymmetry Pienaar exploits in play. 

What is needed is not just an account of what the reflective act constitutes, but a way of distinguishing the different senses in which the entangled state can represent. Indeed, French himself acknowledges that "there is, once again, more to say here when it comes to a detailed phenomenological response to the extended versions of the Wigner's Friend argument" \parencite[7]{french_response_studies2025}. Meeting it requires not merely refining LBF but introducing new distinctions---the task to which we now turn.

The duality between articulating a structure from within versus characterizing a state of affairs from outside points to a distinction between two senses in which a formal description can represent. Call them \emph{thick} and \emph{thin} representation. In the thick sense, representation is a direct correspondence between the formal description and an objective state of affairs: the formalism mirrors how things are independently of any observational situation, and its truth is how well it tracks that observer-independent domain. This is the sense Pienaar assumes, and the one that generates the Cartesian split: read thickly, the collapsed state is a rival description of the same domain, and the internal-external distinction becomes an ontological divide. In the thin sense, representation is the articulation of structural constraints operative within a situation---real and non-arbitrary, but not existing independently of the context they structure. The entangled state then does not mirror an objective domain but articulates the conditions under which any determinate outcome can arise at all---not a picture of how things are, but of how they hang together in the correlational situation.

The thin/thick distinction identifies the confusion underlying this debate: it affects Pienaar’s criticism, and French’s response does not fully resolve it. And it has a natural phenomenological home: thick representation is native to the natural attitude, where the physicist assigns the entangled state as standing for how things are---with complete local legitimacy at that level. The philosophical error is to mistake that local, level-relative thickness for the last word---to carry it up into the overall interpretation of the formalism unscrutinised. The distinction is thus not about the formalism but the scope of representational claims one may make with it: the entangled state represents thickly within the natural attitude, but only thinly from the standpoint of phenomenological reflection on it.

What does representation amount to positively? Here the notion of horizonal structure becomes indispensable. As \textcite{berghoferWaveFunctionRealism2026} have argued in a related context, what the wavefunction in LBF thinly represents is the horizonal structure of the correlational situation---the open, correlated field of possible outcomes within which any determinate result is articulated. The horizon is not a state of affairs but the structural condition under which determinate outcomes can appear at all. The entangled state thus articulates the horizonal constraints on possible outcomes---the correlated possibilities structuring the observer's situation prior to any reflective act---without reifying them as an observer-independent reality. The collapsed state is not a rival description of the same horizon but the articulation of a determinate position within it, the moment when one possibility is actualized and the observer steps forth: "I see $G = g_k$". The competition Pienaar's charge depends on thus dissolves: the two states belong to different levels of engagement, with the formalism deployed differently at each.

\section{Levels of engagement, levels of representation}\label{sec:levels}

The thick/thin distinction identifies the foundational confusion driving the dispute between French and Pienaar, but it remains incomplete: it names two modes of representational engagement without specifying how they are structured, how they relate, or what governs the transition between them. To supply that structure, we propose a three-level account of phenomenological engagement with the correlational situation---one that gives the thin/thick distinction its systematic home and completes the response to Pienaar's Cartesian split charge.

The three levels are as follows. The first is \emph{operative immersion}. At this level, the correlational structure is operatively in place for the observer. The ego- and object-poles are not yet constituted as such; the observer navigates a horizon of correlated possibilities without thematizing either the horizon or her own position within it. Correlation, in the phenomenological sense, is operative here---it structures the situation---but it is not objectified. It is lived, not represented. An immediate objection may arise here: is anyone ever pre-reflectively immersed when doing quantum mechanics? The physicist in the laboratory is already theorizing---writing down Hamiltonians, calibrating apparatus, computing expectation values. The answer is that Level 1 does not name a temporal stage in laboratory practice, a moment that precedes the theoretical work. Rather, it names the correlational structure that is operative in the practice of quantum mechanics regardless of whether the physicist thematizes it. When the physicist sets up an experiment, she is already embedded in a situation structured by the interdependence of her observational capacities, the apparatus, and the system. The interdependence is not something she first posits and then inhabits; it is the condition under which her theoretical positing is possible at all. The point is transcendental, not psychological: Level 1 captures what must already be in place for Level 2 to get off the ground.\footnote{The point can be illustrated by analogy with ordinary perception. When I see a tree, I am pre-reflectively immersed in a perceptual situation structured by horizonal possibilities---I could walk around it, see its other side, attend to its texture. I do not first theorize about horizons and then perceive the tree; the horizonal structure is operative in my perception whether or not I attend to it. Something analogous holds in the laboratory: the interdependence of observer, apparatus, and system is operative whether or not the physicist thematizes it. Nor is the physicist's engagement any less perceptual than the case of the tree---on the contrary, her perception is shaped through and through by her formalism-guided grasp of the situation, as when a rapid clicking is heard not as noise but \emph{as} a detector registering counts.} Nevertheless, the correlational structure operative at this level is not beyond formal articulation. As we argued in the previous section, the entangled state can be read as thinly articulating precisely this structure---the interdependence of observer, apparatus, and system, the open field of correlated possibilities within which any determinate outcome will appear. The thin reading is possible because it does not require the observer to have adopted a theoretical stance toward the situation; it articulates, in formal terms, the structural constraints that are already operative in the observer's engagement. This is the sense in which the entangled state belongs to Level 1: not as a description deployed by the observer, but as a formal articulation of what is operative in the situation prior to any objectifying move. This is compatible with our claim that at Level 1 correlation is lived rather than represented, because the two claims concern different relations. The immersed observer does not represent the correlational structure; she lives in it. The formalism, by contrast, can articulate that structure as it shows up when we reflect phenomenologically on the situation. The thin articulation belongs to Level 1 because of what it articulates, not because it is carried out from within Level 1. Nor is the reflection in question the observer’s own Level-3 act of judging her epistemic position; it is the standpoint of the present analysis, from which the three levels are distinguished in the first place. At Level 2, the objectifying observer uses the entangled state to describe the field she is directed at; at Level 1, the state makes explicit the structure within which any such directedness takes place.

The second level is \emph{natural-attitude objectification}. Here the correlational situation is encoded as a physical configuration and the entangled state is taken as describing how the objectified system stands. This is the physicist's working stance: concrete apparatus, couplings, pointer-readings, intersubjective checkability, and the entire machinery of theoretical description that makes quantum mechanics applicable in practice. At this level, the entangled state represents thickly. The objectifying observer assigns it with a robust object-directed representational relation in mind---the state stands for a physical situation, and its truth is a matter of how well it tracks that situation. Two clarifications are essential here. First, what is objectified at Level 2 is the field the observer is directed \emph{at}; the observer who does the objectifying is not herself a term within it, but the functioning subject \emph{for whom} the objectification is carried out. She figures as an objectified item---one physical system among others---only within the natural attitude of some \emph{further} observer who takes her up as an object in turn; even when she objectifies herself, the functioning ego that carries out the objectification is not, \emph{in the relevant sense}, the object it posits. Level-2 objectification is in this sense standpoint-relative: the same person is functioning subject when she objectifies and objectified system when she is objectified, and which role she occupies is fixed by whose natural attitude is in play. Second, the directedness-at-objects operative here is not yet the constitution of subject and object as \emph{poles}. In the natural attitude the observer lives absorbed in the objects she posits; the ego has not stepped forth as an ego-pole set over against an object-pole. That constitution is the work of reflection, and belongs to Level 3.\footnote{In placing the constitution of the poles at Level 3 we follow the non-egological conception of consciousness invoked above \parencite{gurwitschNonEgologicalConceptionConsciousness1941}, on which the ego is not a constituent of pre-reflective experience but steps forth only in reflective regard. A reader unpersuaded by that conception (cf., e.g., \cite{zahaviQuantumPhenomenologyMeasurement2025}) might instead locate a minimal subject–object structure already on Level 2, treating the reflective act as transforming rather than first constituting that structure. Either way, the collapsed state remains the formal expression of a Level-3 articulation rather than a competing Level-2 description, so the charge of a concealed Cartesian split is answered regardless; adjudicating between the two readings would take us beyond the scope of this paper.} As we shall see in more detail shortly, Level 2 is methodologically indispensable: the formalism can only be applied, calibrated, and tested within the natural attitude, and without it there would be no quantum mechanics to interpret. It is especially important in Wigner's friend scenarios, since it is only at this level that one agent's correlational situation can be taken up as another agent's physical system.

The third level is \emph{reflective articulation}. Here the observer steps back and passes judgment on her epistemic position within the correlational situation. This is the London-Bauer move: the observer "cuts the chain of statistical correlations" by declaring "I see $G = g_k$". This is not a rival physical description of the domain Level 2 describes. It is a different kind of act altogether---the act through which a determinate outcome is constituted and a new objectivity established. The collapsed state that results does not compete with the entangled state for descriptive authority over the same physical situation; it articulates a determinate position within the horizon that the entangled state, read thinly as at Level 1, formally captures. Reflective articulation presupposes the observer's natural-attitude objectification at Level 2---she can articulate an outcome only for a system already objectified, through the apparatus, as described by quantum mechanics---but it is not reducible to it. What it adds is not a further physical description, but the subjective moment through which one among the correlated possibilities is constituted as a definite result.

Two things must be kept apart here: the articulation and its formal expression. The articulation is the reflective act itself---the observer's "I see $G = g_k$". The collapsed state is the form in which its result is recorded in the formalism. As such, it can be taken up again at Level 2: once a result has been articulated, the observer can use the corresponding state as input for objectifying subsequent correlational situations, as she does whenever she predicts the outcome of a further measurement or prepares a new state (see below). What the collapsed state cannot do is shed its provenance. Its availability as Level-2 input is relative to the standpoint and the correlational situation in which the articulation was performed: it informs the observer's own continuing engagement, but it does not license a description of situations for which her result is not a settled fact. As we argue below, this is what the Baumann-Brukner protocol brings out.

Several features of this framework deserve emphasis. First, the three levels are neither three ontologies, nor three competing descriptions of the same domain. They are three modes of engagement with the correlational situation, distinguished by the subject's stance towards it. A single observer occupies all three: pre-reflectively immersed at Level 1, objectifying at Level 2, and articulating at Level 3. The identity of the subject across these levels is crucial, preventing the framework from reintroducing the very dualism it aims to overcome. This identity is not threatened by cases where one observer objectifies another---as when Wigner takes up the friend as a physical system---for there the levels remain those of one and the same functioning subject, while the standpoint-relativity of Level-2 objectification accounts for how a second observer can figure her as an object without displacing her from her own engagement.

Second, the entangled state figures at both Level 1 and Level 2, but in fundamentally different representational modes. At Level 1 it thinly articulates the correlational structure---the interdependence of observer, apparatus, and system prior to any objectifying move. At Level 2 it thickly describes a physical configuration within the natural attitude. The same formal expression is deployed at both levels; what differs is the scope of the representational claim. This is the point the thin/thick distinction was introduced to capture, and the three-level framework is what gives it its systematic grounding.

Third, Level 2 cannot be bypassed. If it were taken to be a dispensable intermediary---meaning LBF could operate purely at Levels 1 and 3, moving directly from transcendental correlation to reflective articulation---the position would become vulnerable to exactly the criticism it seeks to deflect. Without Level 2 there is no account of how the formalism is applied in practice, no space for the intersubjective checkability that makes quantum mechanics a public science, and no framework within which one observer can take up another's laboratory as a physical system. More importantly, bypassing Level 2 would relocate measurement outcomes into a private or merely transcendental register---floating above the physical description and functioning as a Cartesian split. Level 2 is where the formalism acquires concrete purchase, and Level 3 is what stops that purchase from becoming naturalization. Both are needed; neither is sufficient on its own.

With this framework in hand we can return to the Wigner's friend scenario and show that the apparent asymmetry between the two state assignments---the asymmetry on which Pienaar's charge depends---dissolves once the levels are properly distinguished. Consider first the friend, on her own. Setting up and running her experiment, she is immersed in a correlational situation whose structure the entangled state thinly articulates (Level 1); she objectifies the system and apparatus before her, assigning them a state that describes how that objectified configuration stands (Level 2); and, on measuring, she articulates a determinate outcome---"I see $G = g_k$"---cutting the chain of correlations and constituting a definite result (Level 3). All three levels are hers, modes of one and the same functioning subject. Crucially, at her own Level 2 the field she objectifies is the system and apparatus; she is not herself a term within it, but the subject for whom the objectification is carried out. The collapsed state she assigns is the formal expression of her Level-3 articulation, not a Level-2 description of any composite that includes her.

Wigner enters as a second observer, and this is what the scenario adds. Standing outside the lab, he takes up the friend, her apparatus, and the measured system as a single physical configuration and assigns it an entangled state. He too is operating at Level 2---but it is \emph{his} Level 2, and its field now includes the friend, who figured at her own Level 2 only as functioning subject. Crucially, Wigner's own functioning ego is no more a term within his Level-2 field than the friend's is within hers: the exclusion of the functioning subject from her own objectifying field is not a peculiarity of the friend's situation but a structural feature of intentional life as such. His assignment is thickly representational in the sense we have characterized: object-directed, tracking a physical configuration, with full local legitimacy at that level. This is the standpoint-relativity of Level-2 objectification at work. The friend is, at one and the same time, the functioning subject of her own engagement and an objectified system within Wigner's---this is no contradiction, because the two roles belong to two different standpoints.

Pienaar's charge gains its force by treating these two assignments as competing descriptions at the same level. If both the entangled state and the collapsed state are read as Level-2 descriptions---as thick representations of how that objectified configuration stands---then indeed one must be correct and the other incorrect, and the asymmetry becomes an ontological divide. That is exactly what the \textcite{baumann_wigners_2020} protocol demonstrates: within Level 2, the entangled state yields correct predictions and the collapsed state does not. But the whole point of the three-level framework is that the collapsed state is \emph{not} a Level-2 description. It is the formal expression of a Level-3 articulation---the trace of a reflective act, not a physical characterization. The friend is not offering a rival hypothesis about the objective state of the composite system; she is constituting a determinate outcome from within her correlational situation. To compare her collapsed state with Wigner's entangled state as though they were competing answers to the same question is to commit precisely the cross-level confusion that the framework is designed to prevent.

This does not mean the Baumann--Brukner result is irrelevant or can be wished away. The Level-2 fact it establishes---that the entangled assignment is empirically adequate and the collapsed one is not---no phenomenological framework can or should deny. Indeed, Baumann and Brukner note that every interpretation must reckon with it, each paying its own price \parencite[96]{baumann_wigners_2020}. Collapse theories \parencite{ghirardiUnifiedDynamicsMicroscopic1986} avoid the result by denying that macroscopic objects, observers included, can be in superposition; the many-worlds interpretation \parencite{everettRelativeStateFormulation1957} requires that the friend know the total state of the laboratory in order to predict correctly; and QBism \parencite{fuchsQbismWhereNext2023, debrotaRespectingOnesFellow2020}, for which state assignments are personal probability assignments answerable to no external standard of correctness, pays the price of relinquishing the presumption that Wigner's assignment rather than the friend's will be borne out---it must remain open to either. Our three-level account pays a price too. Where QBism gives up such a standard altogether, LBF as reconstructed here retains one, but only level-relatively. The price is a new phenomenological distinction between the level at which the system is objectified (Level 2) and the level at which the outcome is reflectively articulated (Level 3). The Baumann--Brukner result is not denied but relocated: the predictive superiority of the entangled state is a Level-2 phenomenon, showing that within the natural attitude the entangled description is the empirically adequate one.

One might consider the addition of Level 3 an unwarranted philosophical intrusion into the practice of physics. After all, why not accept the responses of the many-worlds or collapse interpretations and maintain a purely naturalistic view of quantum mechanics? The answer can be found in London and Bauer's original manuscript, where they argue that "the formalism of quantum mechanics already implies a well-defined theory of the relation between the object and the observer" \parencite[220]{wheeler_theory_1983}. In other words, quantum mechanics is not just a physical theory, but has an epistemology baked into it from the very beginning. The "faculty of introspection" and the process of "set[ting] up a new objectivity" \parencite[252]{wheeler_theory_1983}, which we place at Level 3 of our framework, are not ad hoc additions but are what quantum mechanics, in London and Bauer's view, has always required. This epistemological dimension of quantum mechanics may be invisible from within the natural attitude, but Baumann and Brukner's protocol reveals the very concrete consequences of ignoring it. Incorrect predictions arise when the collapsed state is misread as an objective, Level-2 description of the friend and her laboratory---and compared, as such, with Wigner's genuine Level-2 assignment---rather than recognized as the formal expression of her Level-3 articulation of her own epistemic position.

But does the Baumann--Brukner result not reach deeper than Level 2? When Wigner performs his measurement on the composite system and communicates the results to the friend, she is forced to acknowledge---within her own experience---that the predictions derived from her collapsed state assignment are incorrect. This seems to undermine her Level-3 articulation from within, not merely from Wigner's external vantage point. If her own subsequent experience contradicts the state she assigned, has her reflective act not been shown to be wrong?

The answer turns on what the friend's reflective act actually claims. Her articulation---"I see $G = g_k$"---constitutes a determinate outcome within a specific correlational situation: the situation structured by her engagement with the apparatus and the measured system at the moment of measurement. It is not a standing prediction about what will happen when Wigner subsequently intervenes, performs a measurement in a superposition basis on the composite system, and communicates his results to her---an intervention that reconfigures the very situation in which the articulation had its sense. When Wigner does intervene, the correlational situation is fundamentally altered. The friend now finds herself in a new situation---one that includes Wigner's measurement, his communication, and the reconfigured physical context that results from his intervention. Her acknowledgment that the predictions derived from the collapsed state are incorrect is itself a new reflective act, performed within this altered correlational situation. It does not retroactively falsify the original act of articulation; it registers that the correlational situation within which that act had its validity has been superseded by a new one.

The Baumann–Brukner result therefore shows something important but more limited than Pienaar assumes. It demonstrates that Level-3 articulations cannot be detached from the correlational situations within which they are constituted and naively projected forward as Level-2 predictions about the outcomes of measurements on the composite system. A reflective act has its validity within a specific correlational context, and that context can be altered by subsequent interventions---including, crucially, interventions by other observers who treat the first observer's situation as a physical system at Level 2. What the result does not show is that the friend's reflective articulation was illegitimate at the level at which it operated. The Scylla–Charybdis dilemma---either the collapsed state is discarded (many-worlds) or it has full physical standing (consciousness-causes-collapse)---is a dilemma only for those who assume that every state assignment must be evaluated at Level 2. Once the levels are distinguished, a third option opens: the collapsed state has full constitutive standing at Level 3 without requiring full physical standing at Level 2, and its context-dependence is not a deficiency but a structural feature of reflective articulation as such.

However, the context-dependence of collapsed states does not render them predictively useless. Rather, it means that such predictions must account for shifts in context. To illustrate how, let us consider the following situation: an observer measures observable $A$ with eigenstates $|a_i\rangle$ and eigenvalues $\lambda_i$ on a system in a state $|\psi\rangle$. She then updates the state of the system to a particular eigenstate of $A$, $|a_n\rangle$, corresponding to the observed eigenvalue $\lambda_n$. From here, she can apply the Born rule to this collapsed state to generate the following predictions.

\begin{enumerate}

    \item For a repeated measurement\footnote{Or a measurement of any observable to whose eigenspace the collapsed state belongs.} of $A$, the Born rule yields the probability distribution $p(i)=|\langle a_i|a_n\rangle|^2$, which, due to the orthogonality of the eigenstates $|a_i\rangle$, is zero except for the term $p(n)=|\langle a_n|a_n\rangle|^2$. Therefore, the distribution predicts that the observer will obtain the previously observed eigenvalue, $\lambda_n$, with probability 1.
    
    \item For a measurement of a non-commuting observable $B$ with eigenstates $|b_j\rangle$ and eigenvalues $\mu_j$, the Born rule yields the probability distribution $p(j)=|\langle b_j|a_n\rangle|^2$. As $|a_n\rangle$ is not an eigenstate of $B$, this probability distribution is not concentrated on a single term but spread across the eigenbasis of $B$.

\end{enumerate}

These examples demonstrate how the statistical distributions yielded by the Born rule depend on the choice of observable to be measured. This is to say that changes in the correlational context are taken into account when using collapsed states to predict the outcomes of subsequent measurements. When determining the probability distribution for a repeated measurement as in example 1, the correlational context is unchanged. There is no need for the observer to objectify this correlational context at Level 2, as they have already articulated their epistemic position within it. This is formally reflected in the fact that the collapsed state remains an eigenstate of the observable to be measured. The observer's Level-3 reflective articulation of their epistemic position within this correlational context can simply be restated, allowing them to predict the measurement outcome with certainty.

However, when predicting the outcomes of measuring a non-commuting observable, as in example 2, the correlational context is changed. The collapsed state is not a unique eigenstate of the observable to be measured, and so has a different role. Rather than restating the observer's Level-3 reflective articulation, the collapsed state functions as input for a Level-2 description of the new correlational context. The observer has not yet articulated her own epistemic position in this correlational context and so must describe it at Level 2: representing the quantum system as a superposition in the eigenbasis of the new observable, and applying the Born rule to predict the probability distribution of outcomes.

A more pressing version of this worry concerns not prediction but preparation. Collapsed states are, after all, indispensable in laboratory practice: every near-pure entangled state a physicist works with is produced only by first measuring and updating on a great many others, isolating the system of interest from its surroundings step by step. If preparing a state requires this cascade of prior collapses, can collapsed states really be confined to Level 3---or must they come down to Level 2 after all? The objection has real force, and we do not dispute its premise: preparation does proceed through a chain of measurements and updates, each yielding a collapsed state on which the next stage depends. What the objection overlooks is the distinction drawn when Level 3 was introduced---between the reflective \emph{act} of articulation and its \emph{result}. When the observer articulates an outcome at Level 3, she constitutes a determinate result; that result, once settled, becomes a fact she can take up in her subsequent Level-2 objectification, exactly as in example 2. Preparation is simply this structure iterated. At no point is the act of articulation itself relocated to Level 2; what descends is always the result an articulation has already produced. This is, indeed, just what London and Bauer describe when the observer, having "set up a new objectivity", attributes to the object a new wave function that henceforth figures in the physics \parencite[252]{wheeler_theory_1983}. One qualification preserves consistency with the framework: that a result counts as a settled fact available for objectification is itself standpoint-relative. The friend's outcome is a fact for her own continuing engagement, and for anyone who treats her measurement as complete; it is not a fact for Wigner, who keeps her in superposition. The re-entry of collapsed states at Level 2 is thus not the readmission of an observer-independent matter of fact, but the same level- and standpoint-relative objectification we have described throughout. Far from showing that the distinction between Level 2 and Level 3 leaks, the indispensability of collapsed states in preparation displays the distinction functioning precisely as intended.

Collapsed states thus remain anchored in Level-3 articulations, but they are not idle: through the Born rule's dependence on the chosen observable, the formalism itself keeps track of the correlational context, allowing collapsed states to inform subsequent prediction and to serve as the input from which new states are prepared---in each case without ever losing their provenance in the articulation whose result they record. The level-relativity that Pienaar reads as instability is, on our account, simply the formalism registering the difference between articulating a position and objectifying a situation.

\section{Conclusion}

We began with the aim of defending and clarifying the London-Bauer-French (LBF) approach in response to Pienaar's critique. Tracing LBF from London and Bauer's manuscript to French's writings, we identified an ambiguity in French's claim that correlation is "expressed" \parencite[36]{frenchFrenchViewLondon2025} by the entangled state---an ambiguity about what representational relation the formalism bears to correlation, and the one Pienaar's critique exploits in arguing that LBF's internal/external distinction is a concealed Cartesian split. Our thin/thick distinction clarifies this: quantum states function either as representations of objective "states of affairs" \parencite[5]{pienaar_french_2025} or as articulations of structural constraints operative within the correlational situation.

Our three-level distinction articulates the phenomenological levels at which these forms of representation operate. At Level 1, operative immersion, the observer is pre-reflectively embedded in the correlational situation; correlation is operative in her experience but neither thematized nor objectified, the entangled state representing it only thinly. Level 1 names the preconditions for Level 2, where the situation is objectified under the natural attitude as a physical configuration and the entangled state comes to represent it thickly. Level 3, reflective articulation, adds the step the act of measurement requires: the observer passes judgement on her epistemic position and thereby articulates a determinate outcome.

These distinctions answer Pienaar's critique on its own terms. The entangled state operates at both Level 1 (thinly articulating the correlational structure) and Level 2 (thickly describing the physical configuration); the collapsed state is the formal expression of the observer's Level-3 reflective articulation. The Scylla-Charybdis dilemma does not arise within LBF once each state's validity is evaluated at its own level, and our response to Baumann and Brukner shows how observers avoid conflict by keeping track of the level at which they operate. This result is internal to LBF, and it is meant to be: Pienaar's charge was that LBF fails on its own terms, and that is the charge we have answered. A QBist may still reject the phenomenological framework itself. The disagreement is then no longer about LBF's coherence but about the comparative price of the two positions, which we do not attempt to settle here. Whether retaining a notion of correct state assignment counts in LBF's favour is itself contested: subjective Bayesians deny that such correctness is ever earned.

The phenomenological distinctions we have drawn remain invisible from within the natural attitude---but this is a feature of the natural attitude itself, which phenomenological analysis is designed to bring into view, not a limitation of the framework. If one accepts the essential role of the observer in quantum mechanics, as both LBF and QBism do, then the French-Pienaar dialogue shows the necessity of these distinctions for any phenomenological approach  that, like LBF, retains a notion of correct state assignment.

Two questions we have set aside deserve acknowledgement. We have not settled whether the wave function, on the LBF reading, is ontic or epistemic, nor whether the view is committed to any stance on locality---questions on which QBism returns definite answers. Our aim has been narrower: to show that the representational role of the entangled state can be clarified in a way that answers Pienaar's charge. We note only that the level-relativity developed here reframes rather than evades these questions: the issue is no longer whether the wave function is "really" ontic or epistemic, but at which level, and with what scope, a representational claim is made.

\DeleteQuotes
\printbibliography

\end{document}